# Constant-Potential Machine Learning Force Field with Explicit Charging Response

Tao Luo [a], Pengfei Ou [a,*]

[a] *Department of Chemistry, National University of Singapore, 3 Science Drive 3, Singapore 117543, Singapore*

[*] Email: pengf.ou@nus.edu.sg

## Abstract

At electrochemical interfaces, the electrode potential controls charge accumulation and solvent structure. A force field can predict energies and forces accurately at individual charge states yet miss their changes upon charging. Here we introduce CR-MACE, an equivariant machine learning force field that learns the charging response directly from density functional theory (DFT) energy and force differences between charge states at fixed geometry. Deriving the atomic forces and the Fermi level from the same energy function enforces thermodynamic consistency. For the Pt(111)/water interface, CR-MACE gives a fixed-geometry differential capacitance of 8.74 $\mu F\ cm^{-2}$, compared with 8.30 $\mu F\ cm^{-2}$ from DFT. Across 15,000 frames from three independent constant-potential *ab initio* molecular dynamics trajectories, CR-MACE predicts the excess electron number with a root-mean-square error of 0.037 $e$. Trained on a single cell size, CR-MACE reproduces the DFT surface charge density at four times the training area. Constant-potential simulations at up to nine times the training area suggest that the lateral cell size affects the potential dependence of the orientation and hydrogen bonding of interfacial water. CR-MACE provides a transferable and thermodynamically consistent force field for constant-potential simulations of electrochemical interfaces.

**KEYWORDS:** constant-potential molecular dynamics • machine-learning potentials • charging energy • electrochemical interfaces • electrode potential

# 1. Introduction

Electrochemical energy conversion and storage depend on the behavior of electrode–electrolyte interfaces.[1-4] At these interfaces, the electrode potential governs surface charge, the structure of the electric double layer, and reaction energetics.[5-11] Even at constant potential, the electrode charge fluctuates as solvent molecules, ions, and adsorbates rearrange. Constant-potential molecular dynamics (MD) based on density functional theory (DFT) captures these fluctuations by allowing the electron number to vary.[12-17] A central challenge is to retain first-principles accuracy over the length and time scales required to resolve the structure and dynamics of the electric double layer.

Machine learning force fields (MLFFs) can extend MD simulations to larger systems and longer time scales while retaining near-DFT accuracy.[18-24] Models such as 4G-HDNNP,[25] PiNNwall,[26] ec-MLP,[27] and DPχ[28] account for polarization and charge redistribution through explicit electrostatic interactions. More recently, de Kam et al. showed the importance of long-range electrostatics for water polarization and work function shifts at stepped Pt surfaces.[29] DP-$N_e$,[30] CP-MLFF,[31] veNNP,[32] and CPMPNN[33] incorporate the electron number or excess charge as an input, whereas EEP-MLFF[34] and TRECI[35] learn potential energy surfaces at different electrode potentials. RAZOR describes the charging response through a second-order expansion of the energy in electrode charge.[36, 37] TCCP-MLP derives the work function from the charge dependence of the total energy,[38] while GC-MACE learns the grand potential as a function of atomic structure and applied potential.[39] At constant potential, the equilibrium electrode charge varies continuously with atomic configuration and, in turn, alters the forces driving atomic motion. Existing approaches that learn energies and forces at individual charge states constrain their changes upon charging only indirectly. A central challenge is therefore to achieve an accurate and thermodynamically consistent prediction of both electrode charge and atomic forces throughout molecular dynamics simulations.

Here we introduce CR-MACE, an equivariant message-passing MLFF that fits DFT energy and force differences directly for pairs of charge states at the same atomic geometry. A dedicated neural network represents the charging energy relative to the neutral interface as a function of local atomic structure and surface charge density without imposing a polynomial dependence on charge. The atomic forces and the Fermi level follow from derivatives of the same total energy, ensuring thermodynamic consistency. We assess charging energies and differential capacitance using fixed-geometry charge scans of the Pt(111)/water interface. For three independent constant-potential trajectories, the root-mean-square error in the predicted excess electron number is 0.037 *e*. We then use constant-potential MD to examine the effect of lateral cell size on electrode charging, water orientation, and hydrogen bonding at the interface.

# 2. Results and Discussion

## 2.1 Framework and Workflow of CR-MACE

At fixed atomic positions, electrode charging alters the forces acting on the interfacial atoms. Conversely, atomic displacements at fixed electron number shift the Fermi level. Maintaining a constant electrode potential therefore requires the electron number to adjust as the atoms move. CR-MACE derives the atomic forces and the Fermi level from a single electronic free energy $E(R, N)$, where $R$ denotes the atomic positions and $N$ the electron number (Figure 1).

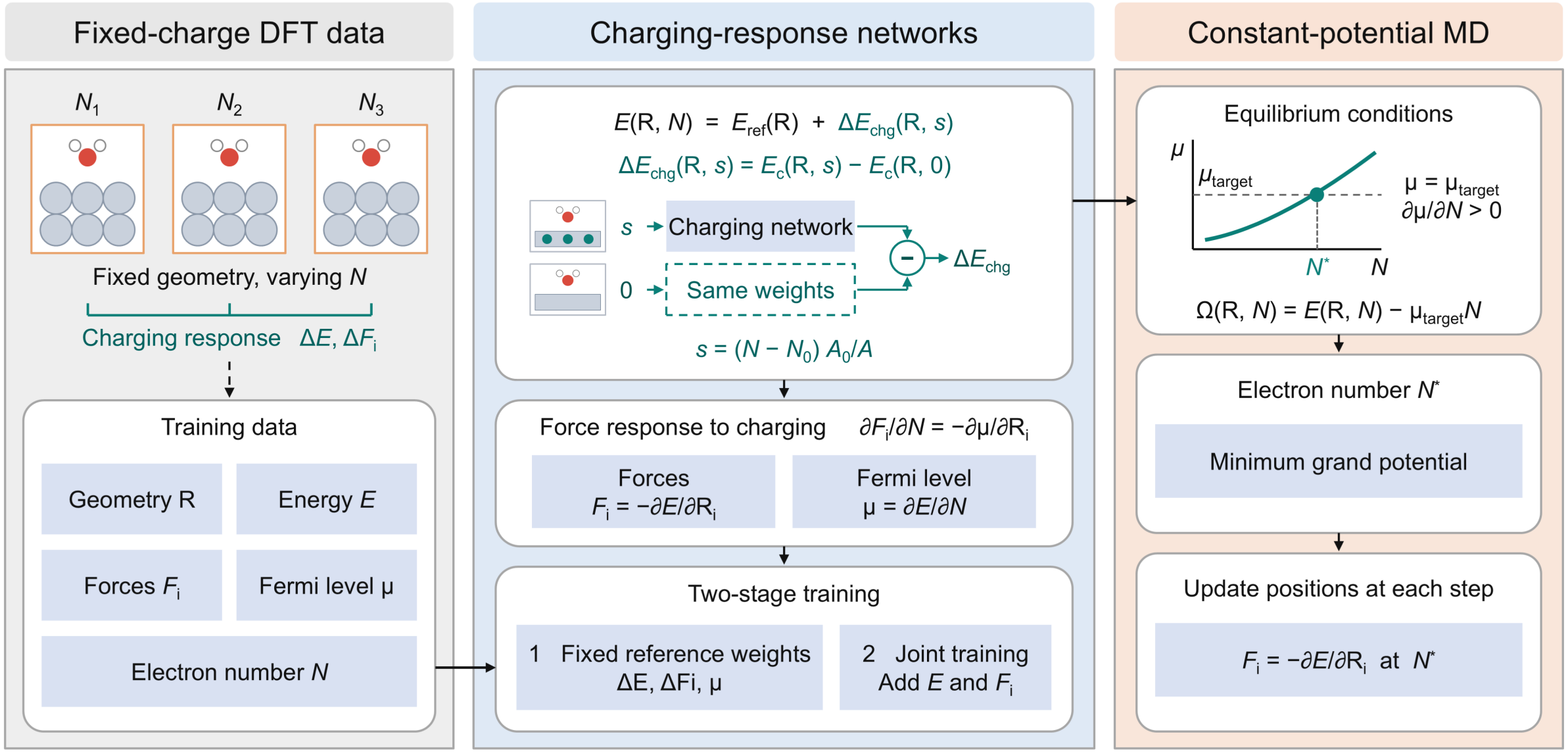

**Figure 1.** CR-MACE workflow for constant-potential molecular dynamics. DFT calculations at several charge states of the same geometry isolate changes in energy and forces upon charging (left). Two coupled networks learn the neutral reference energy and the charging contribution (center). At each MD step, the applied potential determines the equilibrium electron number at which forces are evaluated (right).

We write the total energy as the sum of the neutral reference energy and a charging contribution,

$$E(R,N) = E_{\mathrm{ref}}(R) + \Delta E_{\mathrm{chg}}(R,s) \tag{1}$$

$$\Delta E_{\mathrm{chg}}(R,s) = E_{\mathrm{c}}(R,s) - E_{\mathrm{c}}(R,0) \tag{2}$$

where $E_{\mathrm{ref}}$ is the neutral reference energy and $E_{\mathrm{c}}$ is the output of the charging network. Evaluating the same network at $s$ and at zero ensures that $\Delta E_{\mathrm{chg}}$ vanishes at neutrality. The input $s$ is the excess electron number scaled to the training cell area,

$$s = (N - N_0)\,\frac{A_0}{A} \tag{3}$$

where $N_0$ is the electron number of the neutral simulation cell and $A$ and $A_0$ are the lateral areas of the simulation and training cells, respectively. With $e$ denoting the positive elementary charge, the surface charge density is $\sigma = -es/A_0$. Thus, equal surface charge densities give the same input $s$ regardless of cell size. Differentiating the energy gives the atomic forces, the Fermi level, and the curvature with respect to electron number,

$$F_i = -\left(\frac{\partial E}{\partial R_i}\right)_N, \qquad \mu = \left(\frac{\partial E}{\partial N}\right)_R, \qquad K = \left(\frac{\partial^2 E}{\partial N^2}\right)_R \tag{4}$$

where $F_i$ is the force on atom $i$, $\mu$ is the Fermi level, and $K$ is the curvature with respect to electron number. At fixed geometry, the differential capacitance per unit area is $C_{\mathrm{A}} = e^2/(AK)$. For a given potential change, a smaller positive curvature implies a larger change in charge. Equality of the mixed derivatives yields

$$\frac{\partial F_i}{\partial N} = -\frac{\partial \mu}{\partial R_i}, \tag{5}$$

which relates the change in force upon charging to the Fermi-level shift induced by atomic displacement. Training on force differences between charge states thus constrains the dependence of the Fermi level on local structure. Two coupled equivariant MACE networks encode this dependence (Figure 2a).[22] Both use the same atomic graph, with radial basis functions encoding distances and spherical harmonics encoding directions (Figure 2b). The reference network uses atomic species and positions, while the charging network also receives $s$ at each atom.

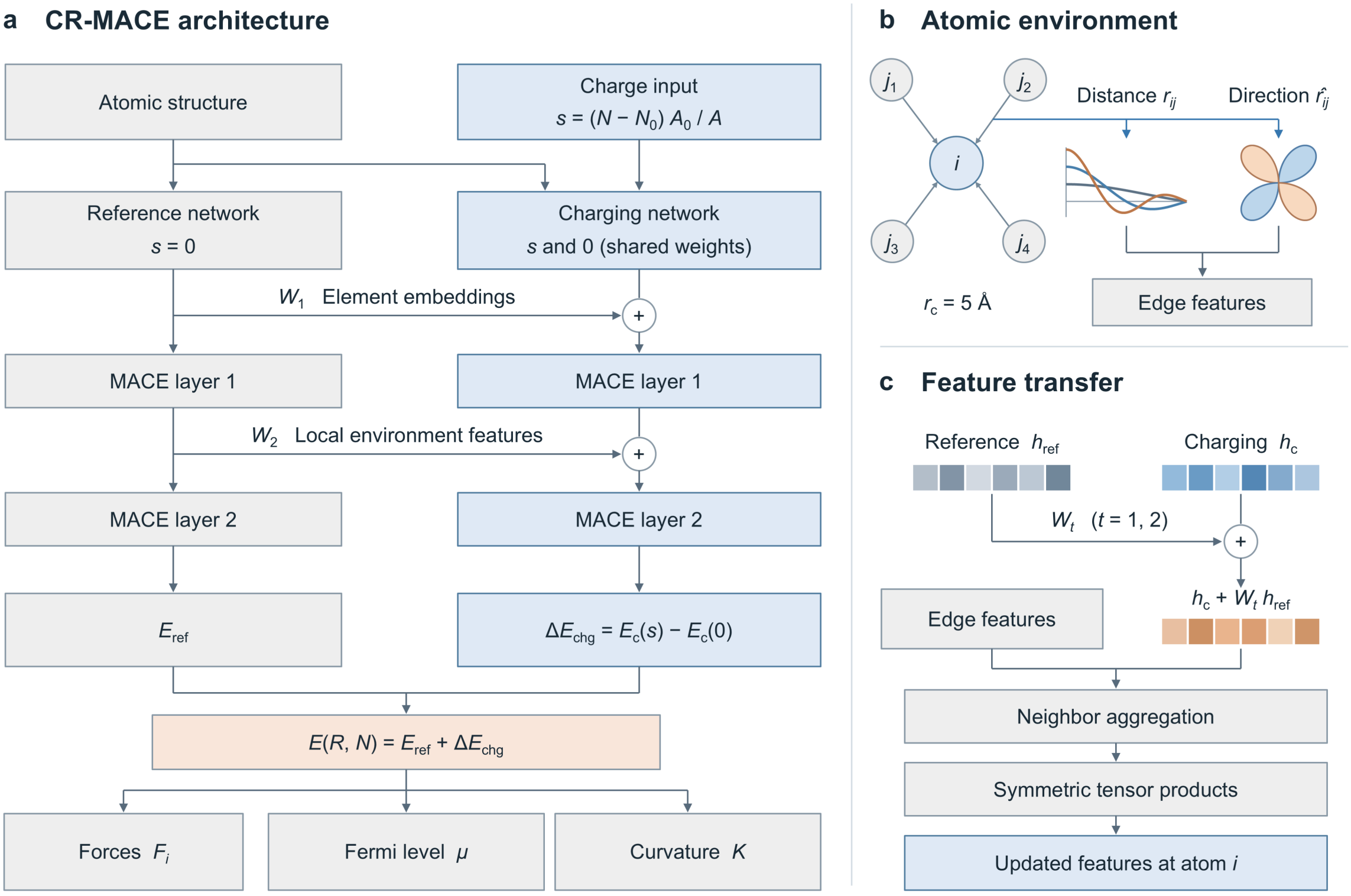

**Figure 2.** Architecture of CR-MACE. (a) Reference and charging networks. The charging network uses the same weights at $s$ and $s = 0$. (b) Radial and angular features of neighboring atoms. (c) Equivariant maps $W_1$ and $W_2$ transfer element embeddings and local environment features, respectively, to the charging network.

Before the first and second interactions, the learned maps $W_1$ and $W_2$ transfer element embeddings and local environment features, respectively, to the charging network (Figure 2c). This coupling allows the same charge increment to produce different force changes at Pt sites with different local water environments. At fixed geometry, the neutral reference cancels in energy and force differences between charge states. These differences, $\Delta E$ and $\Delta F_i$, are evaluated relative to the electron number $N_a$ of each *ab initio* MD (AIMD) frame. Stage I trains the charging network and both maps on $\Delta E$, $\Delta F_i$, and $\mu$ with the reference network fixed. Stage II adds total energies and forces to the loss and optimizes both networks jointly. The root-mean-square error (RMSE) in total energy on the validation set falls from 3.57 to 0.17 meV per atom (Figure S1), while the charging-energy RMSE remains near 0.10 meV per atom (Figure S2).

At each MD step, the equilibrium electron number $N^*$ minimizes the grand potential at the target Fermi level $\mu_{\text{target}}$ (Figure 1),

$$\Omega(R, N) = E(R, N) - \mu_{\text{target}} N. \tag{6}$$

At the minimum, $\mu(R, N^*) = \mu_{\text{target}}$ (Section S1.4). Since $\Omega$ is stationary with respect to $N$ at this minimum, the forces in eq 4 evaluated at $N^*$ are also the forces obtained by differentiating the minimized grand potential at fixed potential. The same energy function therefore determines both the charge exchanged with the reservoir and the forces that drive atomic motion.

## 2.2 Accuracy at Fixed Electron Number and Constant Potential

Figure 3 compares CR-MACE with DFT in two tests. Panels a–c assess energies, Fermi levels, and forces at prescribed electron numbers. Panels d–f assess excess electron numbers at three electrode potentials. CP-MACE[31] and CPMPNN[33] serve as reference models. The fixed-charge validation set comprises 175 states, with seven electron numbers for each of 25 Pt(111)/water geometries. Varying the electron number at fixed geometry isolates the changes in energy and forces due to charging. Training CP-MACE on multiple charge states per geometry improves its predictions of energies, Fermi levels, and forces relative to training on one state per geometry (Figures S3 and S4). The Fermi-level RMSE falls from 260.3 to 102.7 meV. In CR-MACE, the charging network learns the energy and force differences between these states directly. CR-MACE, multicharge CP-MACE, and CPMPNN yield energy RMSEs of 0.17, 0.89, and 7.84 meV per atom, respectively (Figure 3a, Figures S4a and S5a, and Table S1). The corresponding Fermi-level RMSEs are 89.6, 102.7, and 239.4 meV, and the force RMSEs are 9.91, 32.17, and 160.85 meV $Å^{-1}$. At comparable Fermi-level accuracy, CR-MACE thus reduces the energy and force RMSEs by 81% and 69%, respectively, relative to multicharge CP-MACE.

We next tested the models on 15,000 frames from three independent constant-potential AIMD trajectories at −0.6, −0.4, and −0.2 V versus the reversible hydrogen electrode (RHE). For each AIMD frame, the models predicted the electron number, energy, and forces at the corresponding DFT Fermi level. CR-MACE yields the lowest RMSE in excess electron number at all three potentials (Figure 3d–f). Across all 15,000 frames, the RMSE is 0.037 $e$ for CR-MACE, compared with 0.060 $e$ for multicharge CP-MACE (hereafter CP-MACE) and 0.135 $e$ for CPMPNN. Increasing the potential from −0.6 to −0.2 V decreases the mean excess electron number by 0.150 $e$ in CR-MACE and 0.151 $e$ in DFT. CR-MACE underestimates the mean excess electron number by 0.022, 0.030, and 0.022 $e$ at −0.6, −0.4, and −0.2 V, respectively (Table S2). Within each trajectory, the correlation between the predicted and DFT charge fluctuations is stronger for CR-MACE (Pearson $r$ = 0.81–0.94) than for CP-MACE (0.33–0.55) or CPMPNN (0.02–0.29). At each potential, CR-MACE also gives the lowest mean absolute error in electron number and the lowest grand potential and force RMSEs (Figures S6–S8 and Table S2). Because the model and DFT electron numbers differ, the energy comparison includes the electron reservoir term through the grand potential (eq 6). The grand potential RMSE is 0.43 meV per atom for CR-MACE, compared with 0.89 for CP-MACE and 18.07 for CPMPNN (Figure S6). The force RMSE of 37.29 meV $Å^{-1}$ is 22% lower than that of CP-MACE and 79% lower than that of CPMPNN. CR-MACE thus reproduces both the average charge response and the fluctuations around it while maintaining force accuracy.

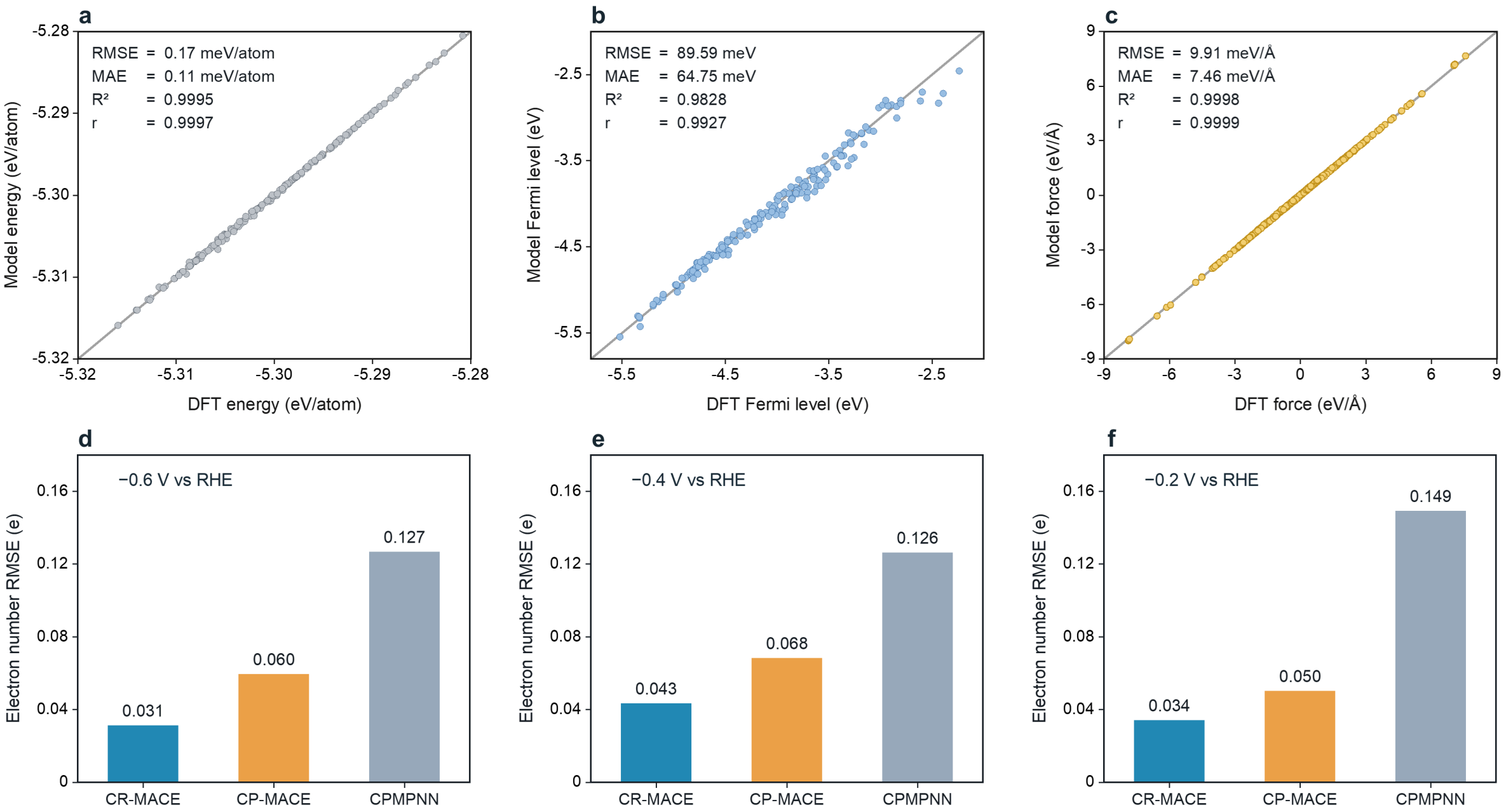

**Figure 3.** Fixed-charge scans and validation on independent AIMD trajectories for Pt(111)/water. (a–c) CR-MACE predictions versus DFT for energy per atom, Fermi level, and Cartesian force components, respectively, for the 175 fixed-charge validation states. (d–f) RMSEs in excess electron number for 15,000 frames from three constant-potential AIMD trajectories at −0.6, −0.4, and −0.2 V versus the reversible hydrogen electrode (RHE), respectively. The DFT Fermi level of each frame served as the target. CP-MACE denotes the multicharge model.

## 2.3 Charging Response and Thermodynamic Consistency

For charging energies computed by direct subtraction on the validation scans, the RMSEs of CP-MACE and CPMPNN are 8.4 and 9.4 times that of CR-MACE, respectively. CR-MACE energy errors remain near zero (Figure 4a). CP-MACE overestimates energies in the middle of the charge range and underestimates them at both ends. CPMPNN errors are larger and mostly positive. These errors vary with charge and do not cancel. The RMSE is 18.4 meV per cell for CR-MACE, 154.9 for CP-MACE, and 173.3 for CPMPNN (Figure S9). CR-MACE also gives the lowest errors in the minimum grand potential and its change from the original AIMD state (Figure S10 and Table S1).

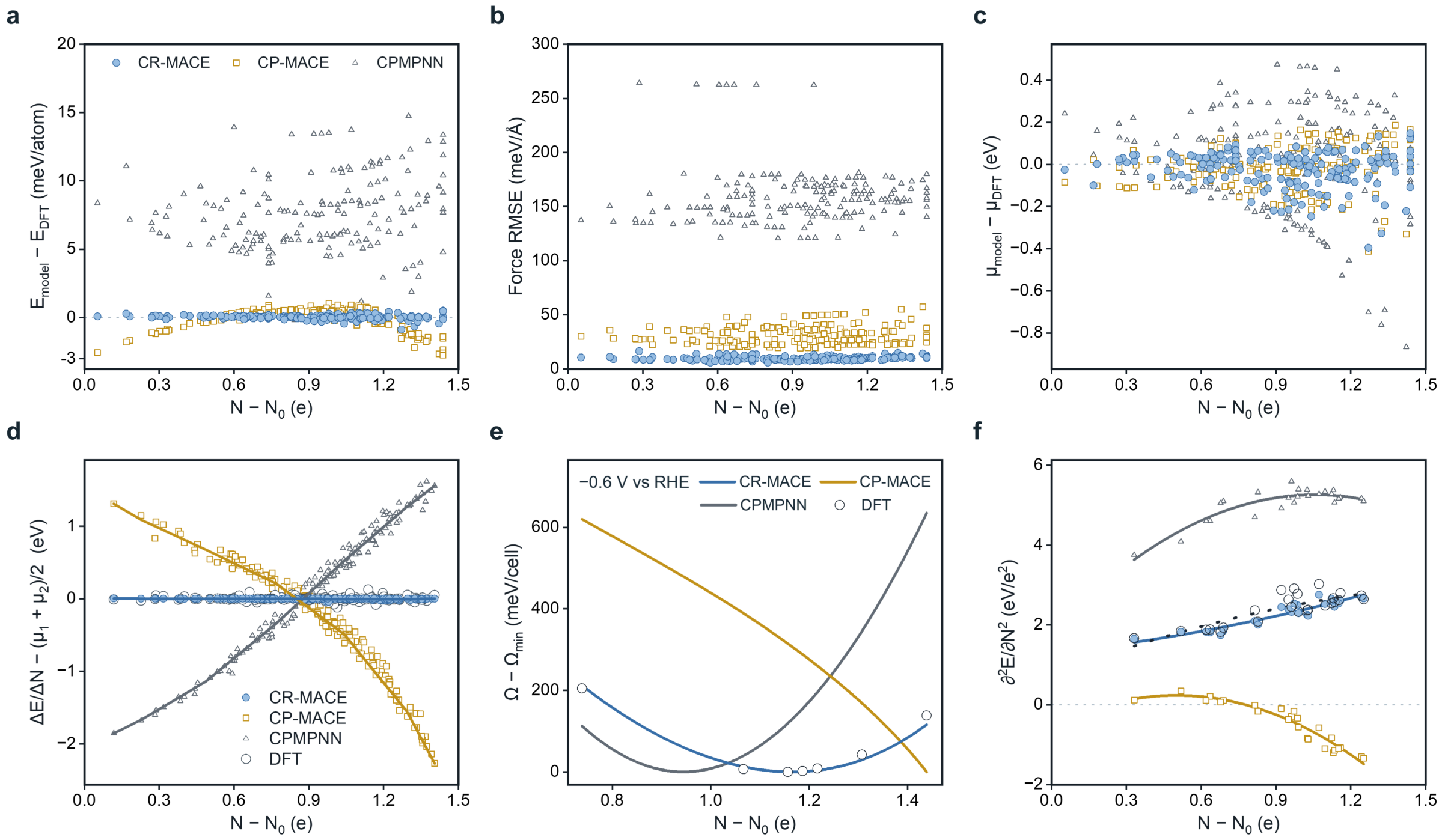

**Figure 4.** Charging response and thermodynamic consistency at the Pt(111)/water interface. (a) Energy error per atom, (b) force RMSE, and (c) Fermi-level error versus excess electron number. (d) Secant slope $\Delta E/\Delta N$ between adjacent states minus their mean Fermi level, plotted at the interval midpoint. Lines connect bin averages. (e) Relative grand potential versus excess electron number at −0.6 V versus RHE. Open circles denote DFT. (f) Energy curvature versus mean excess electron number. Symbols show curvatures from quadratic fits to $E(N)$ for individual geometries. Curves are quadratic fits to these values.

CR-MACE gives the lowest force RMSE for every charge state (Figure 4b). Even its largest RMSE of 16.35 meV $Å^{-1}$ falls below the minima of 19.35 and 120.60 meV $Å^{-1}$ for CP-MACE and CPMPNN, respectively. For changes in force upon charging ($\Delta F$), the CR-MACE RMSE is 4.44 meV $Å^{-1}$, 33% below that of CP-MACE and 67% below that of CPMPNN (Figures S11–S13). CP-MACE predicts the Fermi level more accurately than CPMPNN (Figure 4c) and gives the lowest RMSE for the Fermi-level shift upon charging (40.1 meV, Figure S12b). For CP-MACE, the charging-energy RMSE falls from 154.87 to 21.89 meV per cell when we integrate the predicted Fermi level instead of subtracting total energies (Figure S9 and Table S1). At higher electron numbers, the slope between adjacent energy values falls below the mean Fermi level for CP-MACE and rises above it for CPMPNN (Figure 4d). For both CR-MACE and DFT, this difference remains close to zero across the sampled range. Accordingly, the two routes give nearly identical charging-energy RMSEs for CR-MACE (18.07 and 18.40 meV per cell, Table S1).

A thermodynamically stable electrode charge must minimize the grand potential. For one geometry at −0.6 V versus RHE, we evaluated the grand potential as a function of electron number (eq 6 and Figure 4e). For CR-MACE, Fermi-level matching and grand-potential minimization both give about 1.16 excess electrons, in agreement with DFT. CP-MACE reaches the target near this charge, yet its grand potential continues to decrease as electrons are added. CPMPNN places the minimum at 0.95 excess electrons. For the subset of target Fermi levels accessible to all three models, the mean absolute charge error of CP-MACE rises from 0.030 $e$ for Fermi-level matching to 0.427 $e$ for grand-potential minimization within the search interval. Both criteria yield the same CR-MACE charges with a mean absolute error of 0.026 $e$ (Figure S14). In the discrete test over all 175 targets, the DFT grand potential of the state selected by CR-MACE exceeded the minimum over the seven sampled states by an average of 0.79 meV per cell (Figure S15 and Table S1). The grand potential and the energy have the same curvature with respect to electron number (eq 6). At a minimum with positive curvature, the fixed-geometry differential capacitance is inversely proportional to this curvature (Figure 4f). For most configurations, the fitted curvature is negative for CP-MACE. CPMPNN more than doubles the mean DFT curvature, yielding less than half the DFT capacitance. CR-MACE gives the smallest curvature error for each of the 25 configurations. Its mean fitted curvature corresponds to a capacitance of 8.74 μF $cm^{-2}$, compared with 8.30 μF $cm^{-2}$ from DFT. The same energy function thus describes the charge and its potential dependence at fixed geometry.

## 2.4 Electrode Charging in Larger Supercells

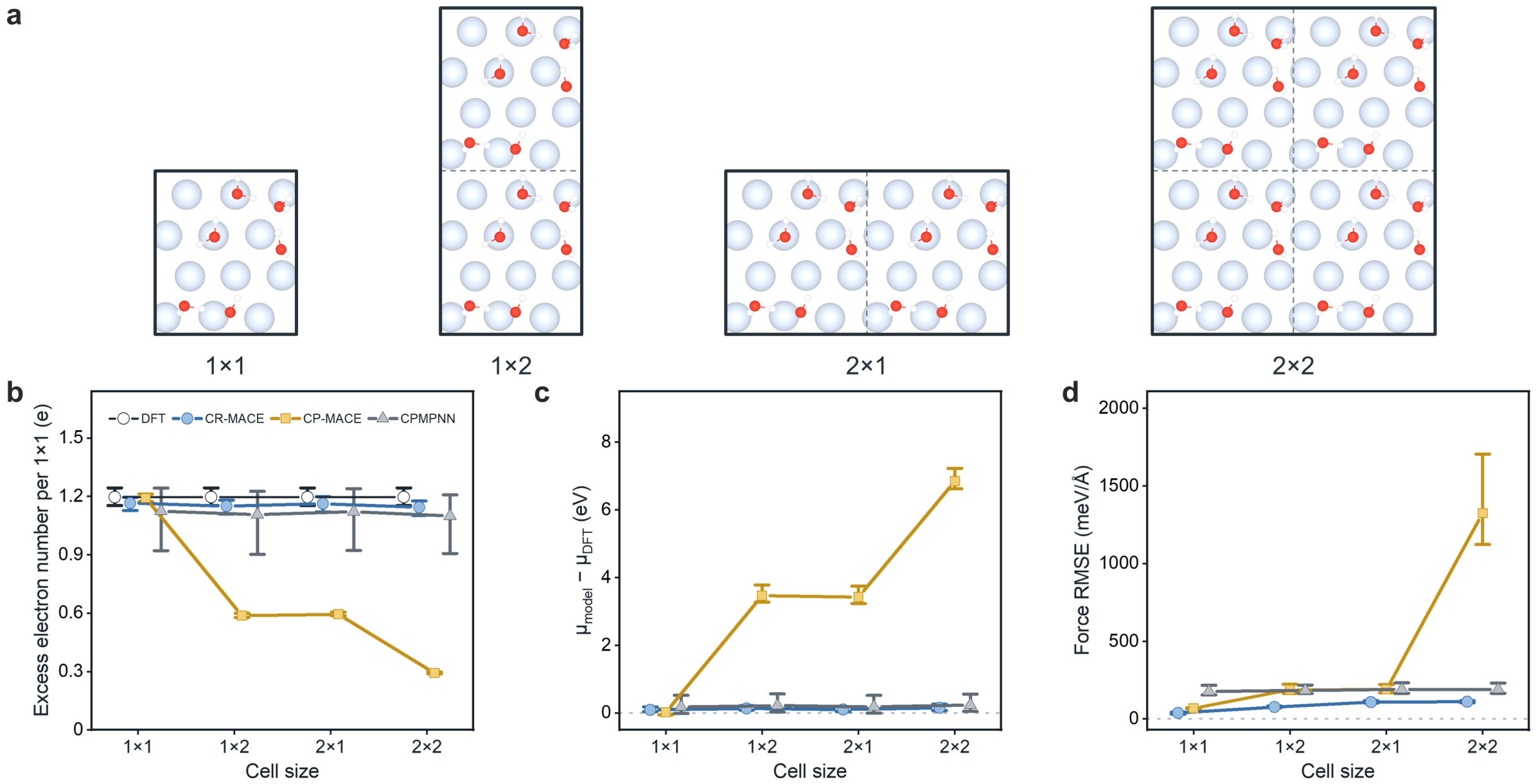

**Figure 5.** Charge and force predictions for Pt(111)/water supercells. (a) Top views of the four simulation cells. (b) Excess electron number per $1 \times 1$ cell at the DFT Fermi level. (c) Fermi-level error (model minus DFT) and (d) force RMSE at the prescribed DFT electron number. Symbols show means over nine Pt(111)/water configurations. Error bars show the minimum and maximum values.

The distinction between total charge and surface charge density becomes critical when extending constant-potential simulations to larger electrodes. At fixed surface charge density, increasing the Pt(111)/water cell from $1 \times 1$ to $2 \times 2$ raises the mean excess electron number from 1.20 to 4.78, more than three times the maximum of 1.44 in the training set (Figure 5a and Figure S16a). By expressing the charging energy in terms of surface charge density (eq 3), CR-MACE preserves the local charging response as the electrode area increases. Without retraining, CR-MACE reproduces the DFT surface charge density across all four cell sizes (Figure 5b), with a relative error of 4.4% in the mean surface charge density of the $2 \times 2$ supercells (Figure S16d). CP-MACE uses the total excess electron number as an input to each atom and predicts the Fermi level from averaged atomic features. Consequently, the predicted total charge remains nearly independent of electrode area, reducing the surface charge density to approximately one-quarter of its original value in the $2 \times 2$ cell (Figure S16b). CPMPNN distributes the excess charge among atoms through normalized attention weights and largely preserves the mean surface charge density. However, the standard deviation of its charge errors across the nine $2 \times 2$ configurations is 3.4 times that of CR-MACE (Figure S16a,c). At the prescribed DFT electron number, the mean Fermi-level errors in the $2 \times 2$ supercells are 0.15, 6.84, and 0.23 eV for CR-MACE, CP-MACE, and CPMPNN, respectively, with corresponding force RMSEs of 111, 1325, and 189 meV $Å^{-1}$ (Figure 5c,d). CR-MACE thus provides the most accurate description of both electrode charging and atomic forces in the larger supercells.

## 2.5 Size Effects in Constant-Potential Molecular Dynamics

In the $1 \times 1$ Pt(111)/water cell, the first water layer contains only six molecules on average. The reorientation of even a single water molecule can therefore appreciably change the instantaneous mean orientation of this layer. Increasing the lateral cell size to $3 \times 3$ extends the shortest repeat distance from 8.3 to 25.0 Å and increases the mean first-layer population to 57 water molecules (Figure 6a). Using CR-MACE, we examined the dependence of double-layer charging, water orientation, and hydrogen bonding on cell size at four electrode potentials from −0.6 to 0 V versus RHE.

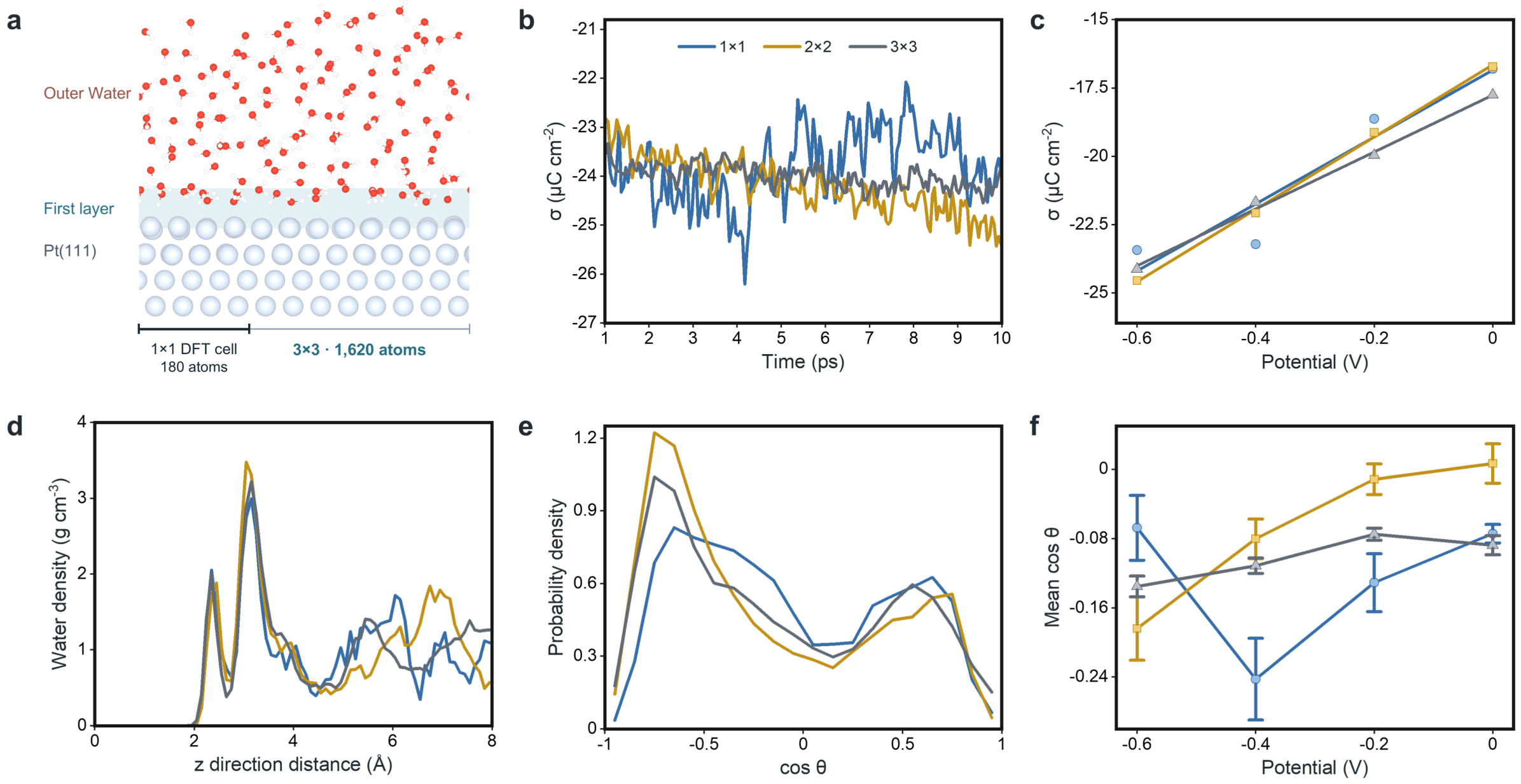

**Figure 6.** Electrode charging and water structure in constant-potential CR-MACE simulations. (a) Side view of the $3 \times 3$ interface. (b) Surface charge density over time at −0.6 V (50 fs averages) and (c) its mean versus potential, with linear fits. (d) Water density profiles and (e) first-layer water orientation distributions at −0.6 V. (f) Mean first-layer water orientation $\langle \cos \theta \rangle$ versus potential. Negative values indicate that the water molecules are preferentially oriented toward Pt. Each simulation lasted 10 ps, with the final 5 ps used for analysis in panels (c–f). Error bars in (f) show the standard deviation of five 1 ps block means.

At −0.6 V, the standard deviation of the instantaneous surface charge density over the final 5 ps decreases with cell size, from 0.69 in the $1 \times 1$ cell to 0.41 and 0.22 $\mu C\ cm^{-2}$ in the $2 \times 2$ and $3 \times 3$ cells (Figure 6b). Both larger cells show a nearly linear dependence of charge density on potential (Figure 6c). As the potential decreases from −0.4 to −0.6 V, the magnitude of the surface charge density increases by 2.47 and 2.44 $\mu C\ cm^{-2}$ in the $2 \times 2$ and $3 \times 3$ cells, respectively. Both changes exceed ten times the increase in the $1 \times 1$ cell (0.22 $\mu C\ cm^{-2}$). Linear fits over the four potentials give capacitances of 12.2, 13.2, and 10.4 $\mu F\ cm^{-2}$ for the $1 \times 1$, $2 \times 2$, and $3 \times 3$ cells, respectively. All exceed the fixed-geometry value of 8.74 $\mu F\ cm^{-2}$ (Figure 4f), consistent with a contribution from solvent reorganization.[8-10]

At −0.6 V, the first water density peak near 2.4 Å changes little with area, but the dominant peak near 3.1 Å is higher in both larger cells (Figure 6d). The orientation distributions are bimodal. Water aligns most strongly toward Pt in the $2 \times 2$ cell and least strongly in the $1 \times 1$ cell (Figure 6e). At each negative potential, the variation in mean orientation among the five 1 ps blocks decreases with increasing cell size (Figure 6f). The $1 \times 1$ cell has the highest in-plane O–O peak (Figure S17a–c) but the fewest intralayer hydrogen bonds per first-layer water molecule at −0.4 V (Figure S17d), reflecting the orientational dependence of hydrogen bonding.[40] As the potential decreases from −0.4 to −0.6 V, water molecules align more strongly toward Pt and the mean number of intralayer hydrogen bonds decreases in both larger cells. The $1 \times 1$ cell shows the opposite trends over the same interval. Thus, cells with similar fitted capacitances can exhibit different trends in water orientation and hydrogen bonding.

## 3. Conclusions

In this work, we have developed CR-MACE, a constant-potential machine learning force field that explicitly learns the charging response of electrochemical interfaces. Separating the charging energy from the neutral reference energy allows CR-MACE to learn directly from DFT energy and force differences between charge states at fixed geometry. Deriving the atomic forces and the Fermi level from the same energy function ensures thermodynamic consistency. For Pt(111)/water, CR-MACE reproduces DFT charging energies with an RMSE of 18.4 meV per cell and the fixed-geometry differential capacitance to within approximately 5%. Across 15,000 frames from three independent constant-potential AIMD trajectories, CR-MACE predicts the excess electron number at the DFT Fermi level with an RMSE of 0.037 *e*.

Expressing the charging energy in terms of surface charge density enables simulations over a ninefold range in electrode area without retraining. These simulations show that similar differential capacitances can mask distinct potential-dependent changes in water orientation and hydrogen bonding. CR-MACE provides a thermodynamically consistent framework for investigating electrode charging and the molecular response of electrochemical interfaces to applied potentials.

## Supporting Information

Computational methods, model training and validation, constant-potential AIMD benchmarks, charging response, charge equilibration, size transferability, and interfacial water structure (Sections S1.1–S1.4, Figures S1–S17, and Tables S1–S2).

## Author Information

**Corresponding Author**

Pengfei Ou: pengf.ou@nus.edu.sg

## Conflict of Interest

The authors declare no competing financial interests.

## Acknowledgments

The computational work for this article was partially performed on resources of the National Supercomputing Centre, Singapore (https://www.nscc.sg). P.O. also acknowledges support from the National University of Singapore Presidential Young Professorship Start-Up Grant (A-0010024-00-00).

## Data Availability Statement

The data that support the findings of this study are available from the corresponding author upon reasonable request.

# Supporting Information for

# Constant-Potential Machine Learning Force Field with Explicit Charing Response

Tao Luo [a], Pengfei Ou [a,*]

[a] *Department of Chemistry, National University of Singapore, 3 Science Drive 3, Singapore 117543, Singapore*

[*] Email: pengf.ou@nus.edu.sg

## Table of Contents

# Appendix S1 Computational Methods

## S1.1 DFT and Constant-Potential AIMD Calculations

The Pt(111)/water interface comprised four Pt layers (12 atoms per layer) and 44 water molecules in an 8.33 Å × 9.62 Å × 50.00 Å cell with a surface area of 80.11 $Å^2$. The bottom two Pt layers were fixed. Density functional theory (DFT) calculations were performed with VASP[1] using the projector augmented-wave method,[2, 3] the Perdew–Burke–Ernzerhof functional,[4] and D3 dispersion with Becke–Johnson damping.[5, 6] We used a plane-wave cutoff of 400 eV and sampled only the Γ point. In the nonlinear electrolyte model implemented in VASPsol++, we set the bulk electrolyte concentration to 1.0 mol $L^{-1}$ and the ionic radius to 4.0 Å.[7, 8] Constant-potential ab initio molecular dynamics (AIMD) simulations were performed with CP-VASP[9, 10] at 300 K using a Nosé–Hoover thermostat[11, 12] and a 1 fs time step. For model development, we ran 1 ps trajectories at potentials from −0.6 to +0.9 V in 0.3 V increments. Three additional trajectories at −0.6, −0.4, and −0.2 V started from the same geometry. The first 5 ps of each provided 15,000 test frames in total (5,000 per potential). The standard hydrogen electrode (SHE) reference of 4.60 V was adopted from previous calibrations against experimental potentials of zero charge.[13, 14] Potentials are reported versus the reversible hydrogen electrode (RHE) at pH 7.[15] Here, $\mu$ is the Fermi level relative to the bulk solution and $e$ is the elementary charge.

$$U_{\mathrm{SHE}} = -\frac{\mu}{e} - 4.60\,\mathrm{V}$$

$$U_{\mathrm{RHE}} = U_{\mathrm{SHE}} + (0.059\,\mathrm{V}) \times \mathrm{pH}.$$

## S1.2 Reference Data and Model Training

For each of 75 AIMD geometries, single-point DFT calculations sampled seven electron numbers spanning 0.70 $e$. For the six additional states, energy and force differences were evaluated relative to the original AIMD electron number $N_a$ at fixed geometry. CR-MACE, multicharge CP-MACE, and CPMPNN used the same training and validation split. The 450 training states comprised 350 states from 50 seven-state scans and 100 additional configurations at their original electron numbers. The largest excess electron number in the training set was 1.44. The remaining 25 scans (175 states) formed the validation set. All energy labels were electronic free energies from fixed-electron-number calculations. The two MACE networks[16] in CR-MACE were trained in two stages. In stage I, we held the reference network fixed and trained the charging network and both linear maps on Fermi levels and on energy and force differences between charge states. Single-state configurations contributed only to the Fermi-level loss. In stage II, we added total energies and forces to the loss and optimized both networks jointly. We trained two CP-MACE models[17] using all available charge states (CP multi) or one charge state (CP single) per training configuration. Unless otherwise specified, CP-MACE denotes the multicharge model. For CPMPNN,[18] the energy was reconstructed from the predicted grand potential $\Omega'$ and Fermi level $\mu$ as $E = \Omega' + (N - N_0)\mu$, where $N_0$ is the neutral electron number. This expression uses the excess electron number and the model Fermi level. Forces were taken directly from CPMPNN.

### S1.3 Model Validation

The three independent AIMD trajectories were excluded from training. We used the same model parameters as in the fixed-charge comparison. For each frame, we varied the electron number at fixed geometry until the model Fermi level equaled the DFT value $\mu$ (Figure 3d–f and Figure S8). The root-mean-square deviation of the DFT Fermi level from its target was 0.51–0.52 meV across the three trajectories. We compared the model energy and forces at the predicted electron number with the DFT values at the reference electron number for the same geometry (Table S2 and Figure S7). At this common Fermi level, the grand potential error is $\delta\Omega = \delta E - \mu\delta N$ (Figure S6), where $\delta E$ and $\delta N$ are the errors in electronic free energy and electron number, respectively (model minus DFT). Energy and grand potential errors were normalized per atom. Root-mean-square errors (RMSEs) in forces and force changes include all three Cartesian components for each of the 180 atoms, including those in the two fixed Pt layers.

For each seven-state scan, we computed charging energies either by subtracting total energies or by integrating the Fermi level with the trapezoidal rule, starting at $N_a$. We compared both estimates with the same DFT energy differences (Figure S9). The fixed-geometry differential capacitance per unit area was calculated as $C_{\mathrm{A}} = e^2/(A\langle K\rangle)$, where $\langle K\rangle$ is the mean curvature obtained from quadratic fits to $E(N)$ for each of the 25 configurations. Fermi-level matching and grand-potential minimization were compared for target Fermi levels accessible to all three models (Figure S14). In a separate discrete test, we minimized the grand potential over the seven sampled states of each geometry for all 175 targets (Figure S15). For the supercell calculations (Figure 5 and Figure S16), nine configurations from the −0.6 V AIMD test trajectory were replicated laterally at fixed surface charge density. We recalculated the DFT forces and Fermi level at the prescribed electron number for each supercell. CR-MACE retained its original parameters. Only the CP-MACE and CPMPNN models used for this size comparison underwent additional training on small-cell data.

### S1.4 Constant-Potential Molecular Dynamics

Constant-potential CR-MACE simulations were performed for $1 \times 1$, $2 \times 2$, and $3 \times 3$ cells at −0.6, −0.4, −0.2, and 0 V versus RHE. At each MD step, Brent’s method was used to solve $\mu(N) = \mu_{\mathrm{target}}$ over an interval scaled with electrode area. Forces were evaluated at the equilibrium electron number. Each trajectory ran for 10 ps at 300 K with a Nosé–Hoover thermostat and a 1 fs time step. We analyzed the final 5 ps of each run. For each cell size, the slope of a linear fit of mean surface charge density versus potential gave the differential capacitance per unit area.[19] We assigned water molecules to the first layer if their O atoms lay within 3.5 Å of the outermost Pt plane. The angle $\theta$ was measured between the water dipole and the outward surface normal. In-plane O–O pair counts were normalized by the expected counts for a uniform distribution within each annulus using the instantaneous first-layer population. Intralayer hydrogen bonds were identified by an O⋯O distance below 3.5 Å and an H–O⋯O angle below 30° at the donor oxygen.[20] We counted each intralayer hydrogen bond once for each participating molecule and divided the total count by the sum of the first-layer water populations over all analyzed frames.

# Appendix S2 Supplementary Figures and Tables

## S2.1 Model Training

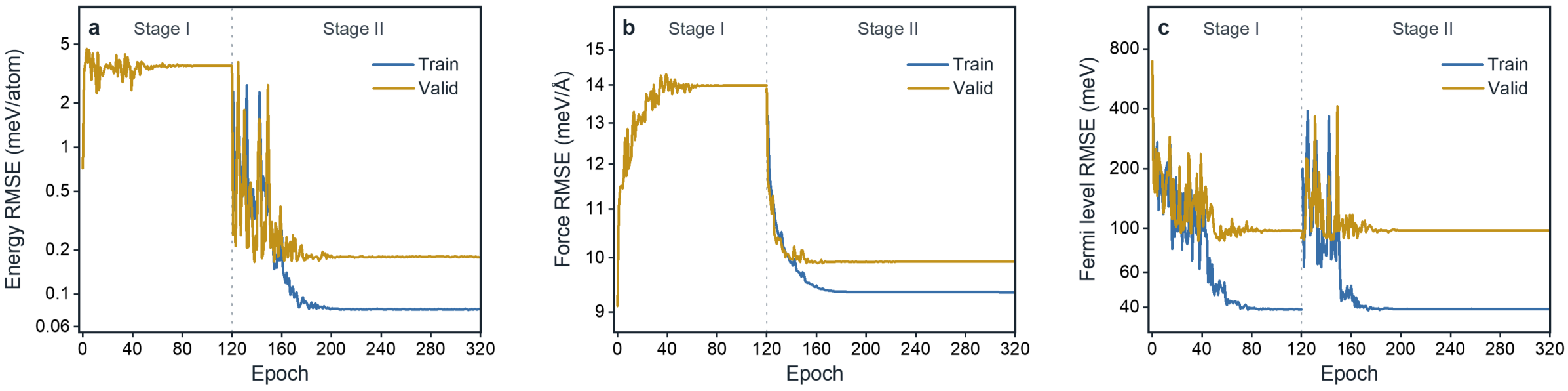

**Figure S1.** CR-MACE training and validation RMSEs for (a) energy per atom, (b) forces, and (c) Fermi level. The vertical axes are logarithmic. Training RMSEs in panels a and b were not recorded during stage I. Stages I and II lasted 120 and 200 epochs, respectively.

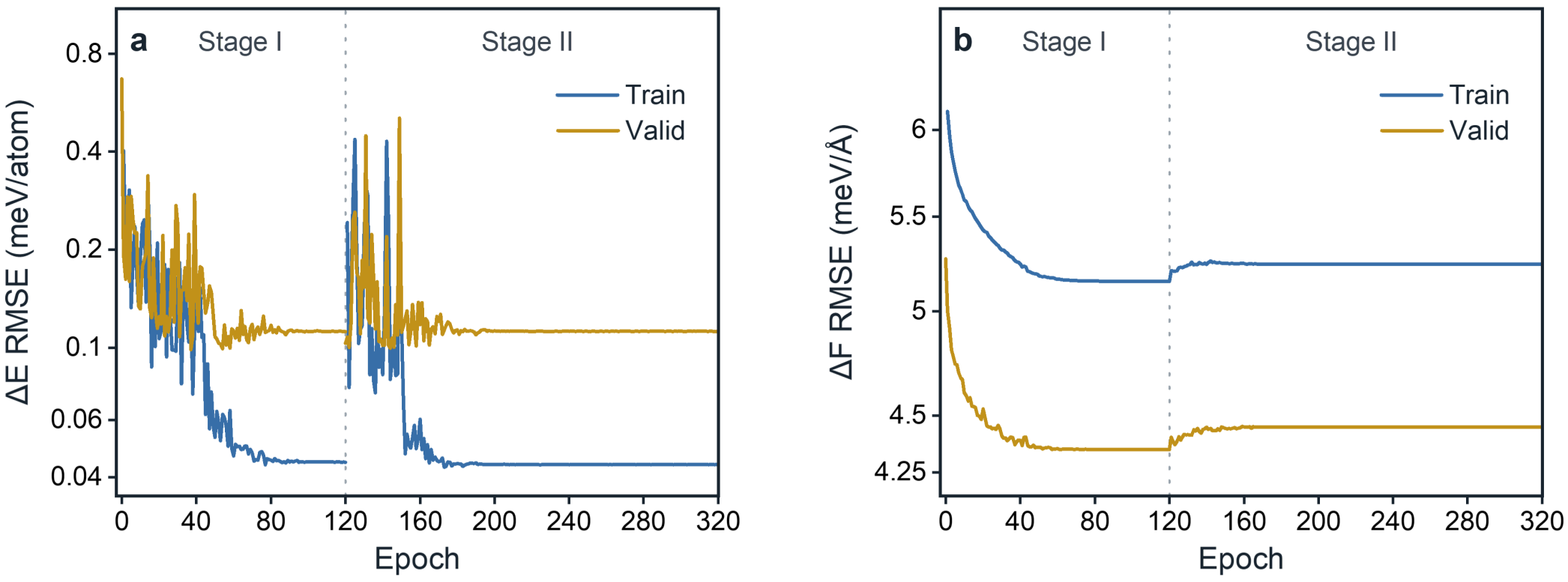

**Figure S2.** Training and validation RMSEs for charging-induced changes in (a) energy per atom and (b) forces. The vertical axes are logarithmic. The dashed line separates the two training stages.

## S2.2 Prediction Accuracy

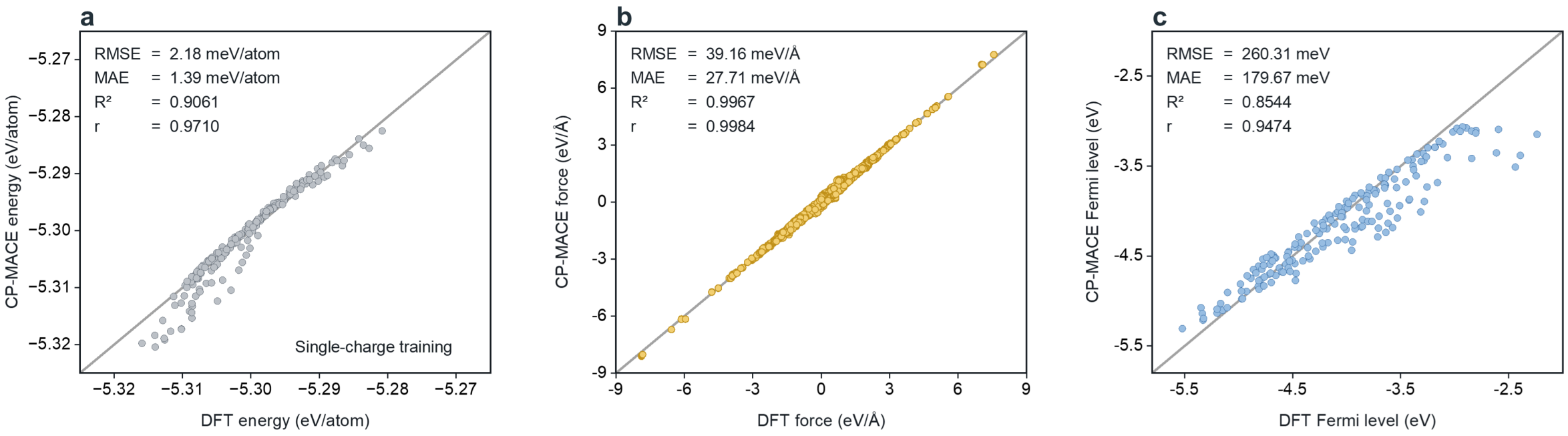

**Figure S3.** Single-charge CP-MACE predictions versus DFT for (a) energy per atom, (b) Cartesian force components, and (c) Fermi level. In Figures S3–S5, panel b shows a subset of the force components. The reported force statistics include all three Cartesian components for all 180 atoms.

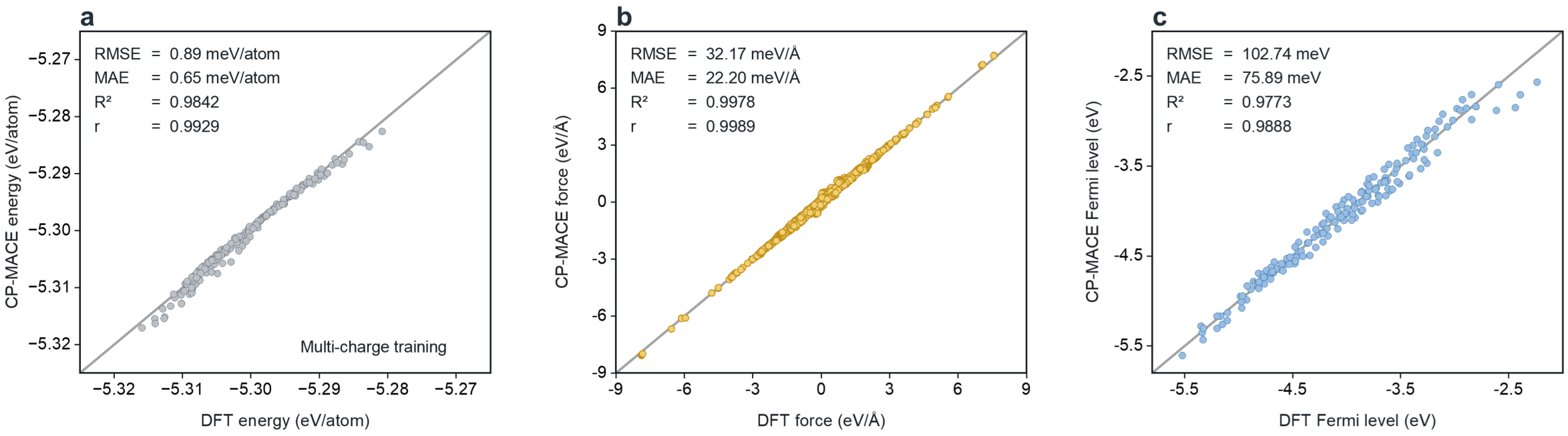

**Figure S4.** Multicharge CP-MACE predictions versus DFT for (a) energy per atom, (b) Cartesian force components, and (c) Fermi level.

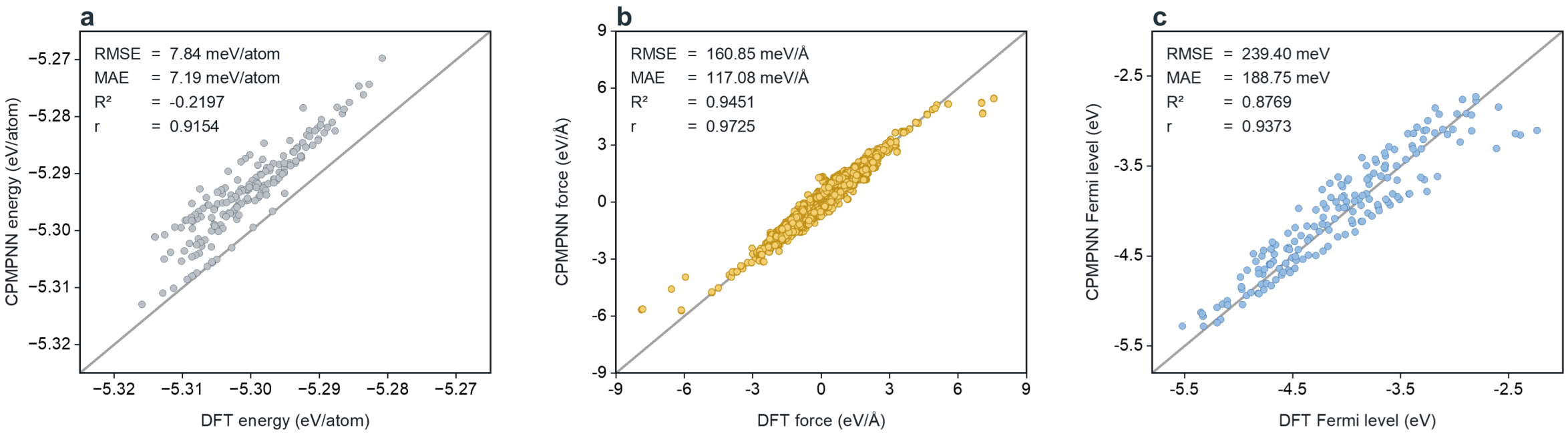

**Figure S5.** CPMPNN predictions versus DFT for (a) reconstructed energy per atom, (b) Cartesian force components, and (c) Fermi level. Section S1.2 describes the energy reconstruction.

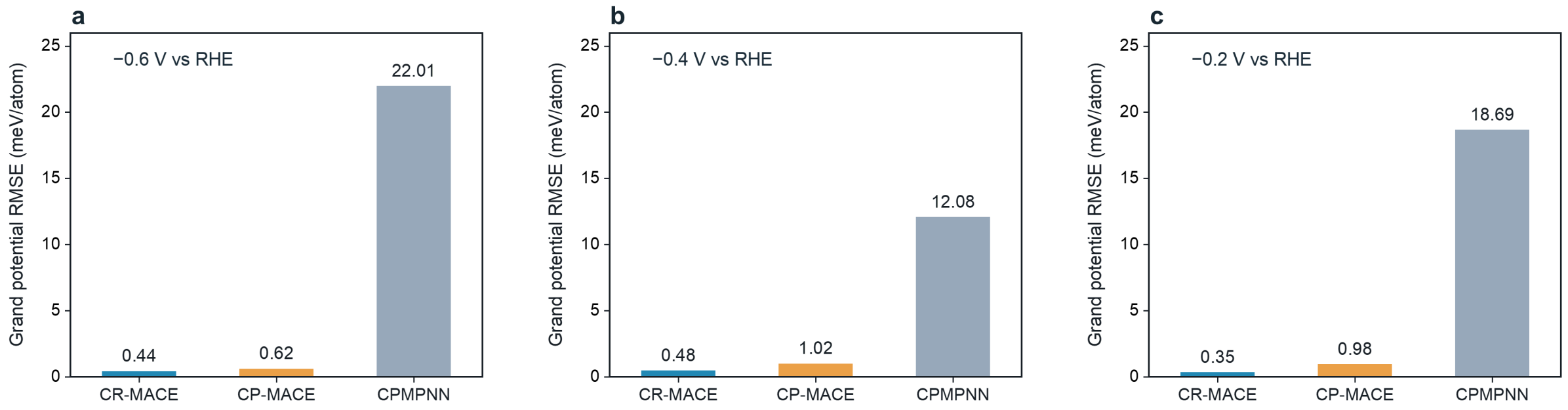

**Figure S6.** Root-mean-square errors in grand potential per atom relative to DFT at (a) −0.6, (b) −0.4, and (c) −0.2 V versus RHE. Figures S6–S8 compare CR-MACE, multicharge CP-MACE, and CPMPNN on 15,000 frames from three independent AIMD trajectories (5,000 per potential). Model and DFT grand potentials were evaluated at the same Fermi level using their respective electron numbers.

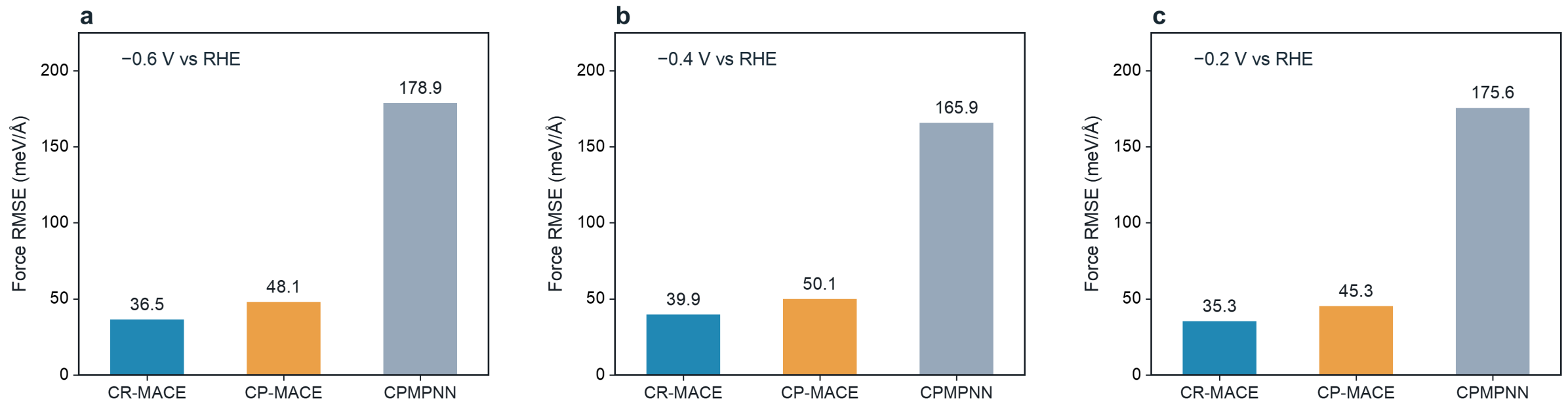

**Figure S7.** Root-mean-square errors in Cartesian force components relative to DFT at (a) −0.6, (b) −0.4, and (c) −0.2 V versus RHE. The RMSEs include all three Cartesian force components for each of the 180 atoms.

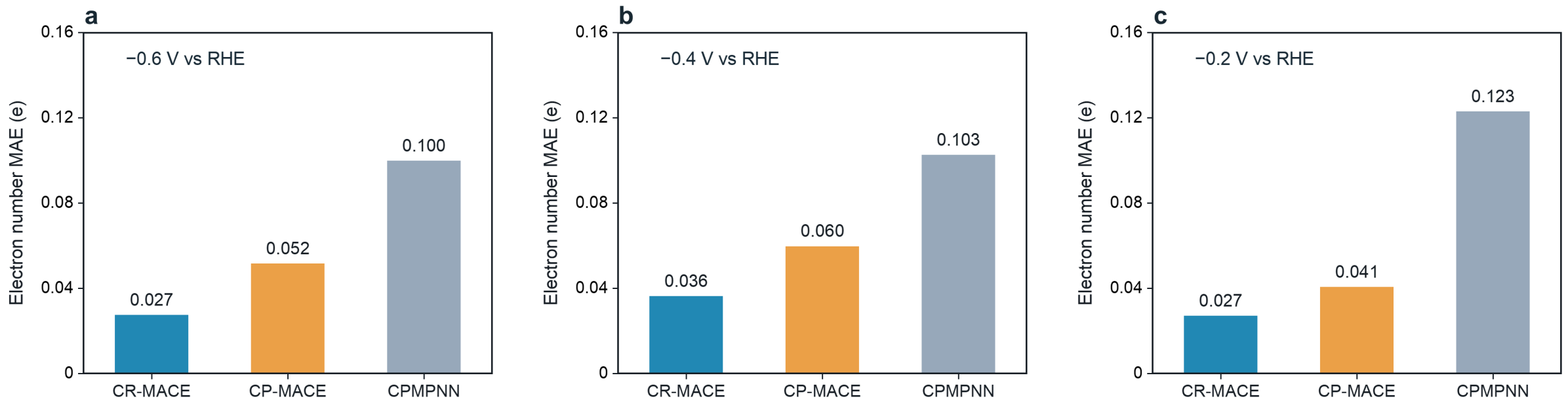

**Figure S8.** Mean absolute errors in excess electron number relative to DFT at (a) −0.6, (b) −0.4, and (c) −0.2 V versus RHE.

### S2.3 Charging Response

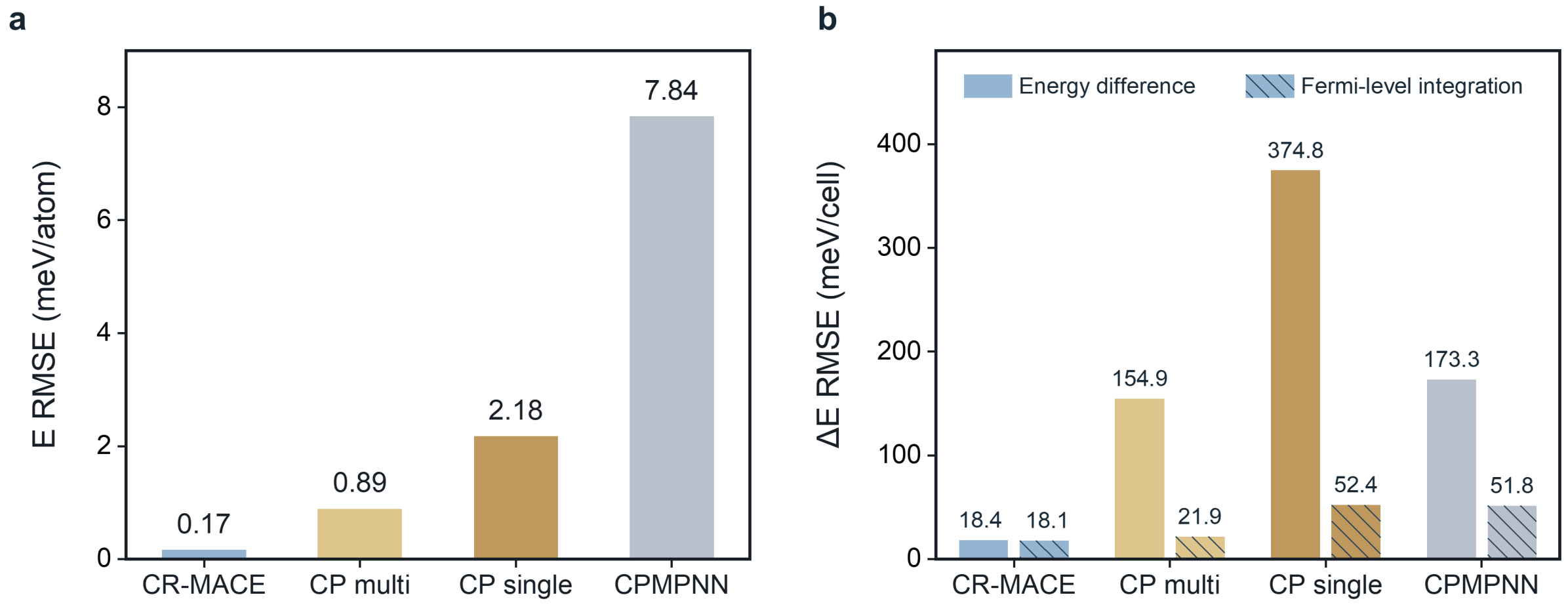

**Figure S9.** RMSEs for (a) total energy per atom and (b) charging energy per cell. In (b), solid bars show errors from direct subtraction of total energies and hatched bars show errors from integrating the Fermi level. Both use the same DFT energy differences as the reference.

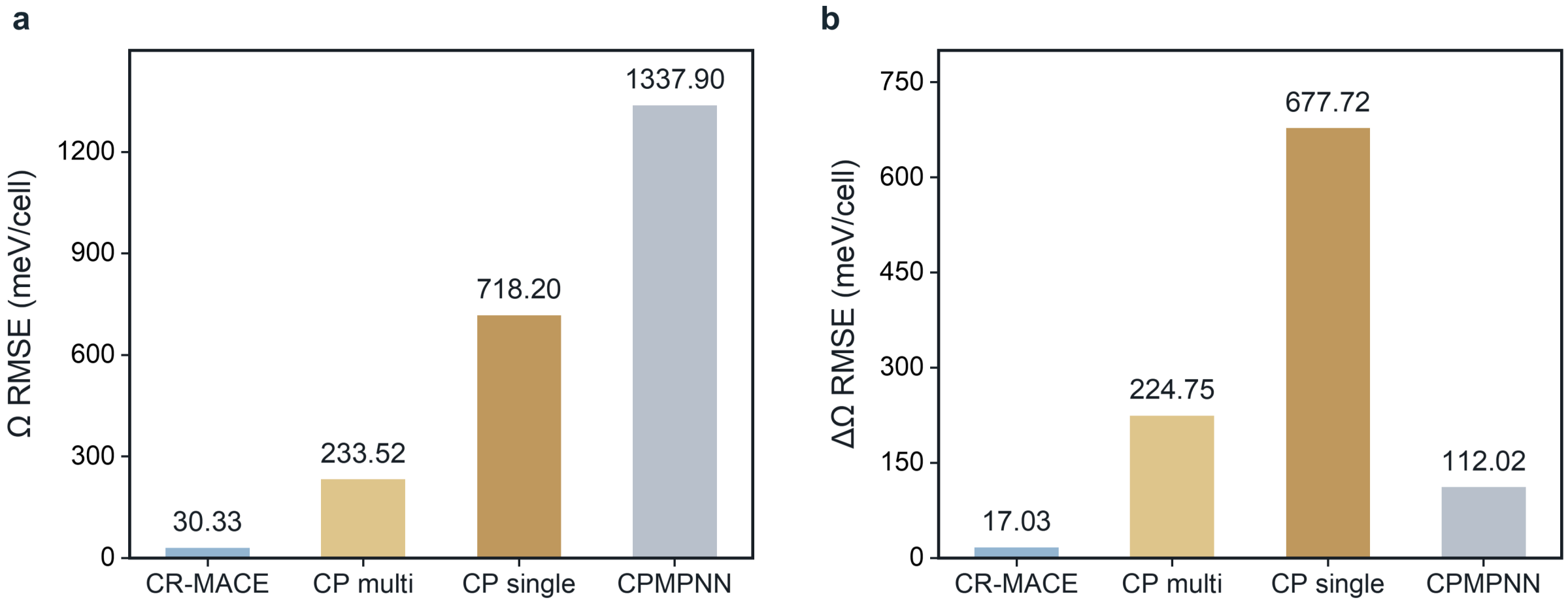

**Figure S10.** RMSEs for (a) the minimum sampled grand potential and (b) the change in grand potential from the AIMD state to this minimum. For each target Fermi level, we identified the minimum separately for DFT and for each model using the same seven charge states.

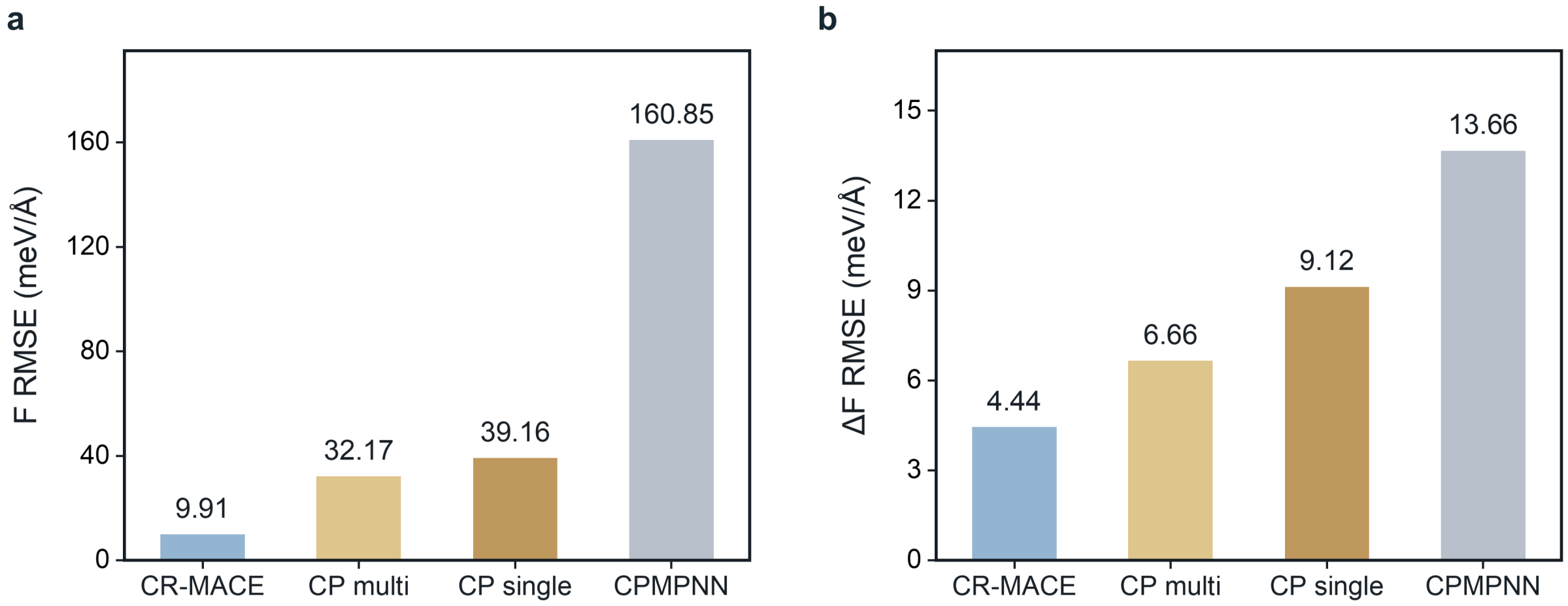

**Figure S11.** RMSEs for (a) Cartesian force components and (b) their changes upon charging.

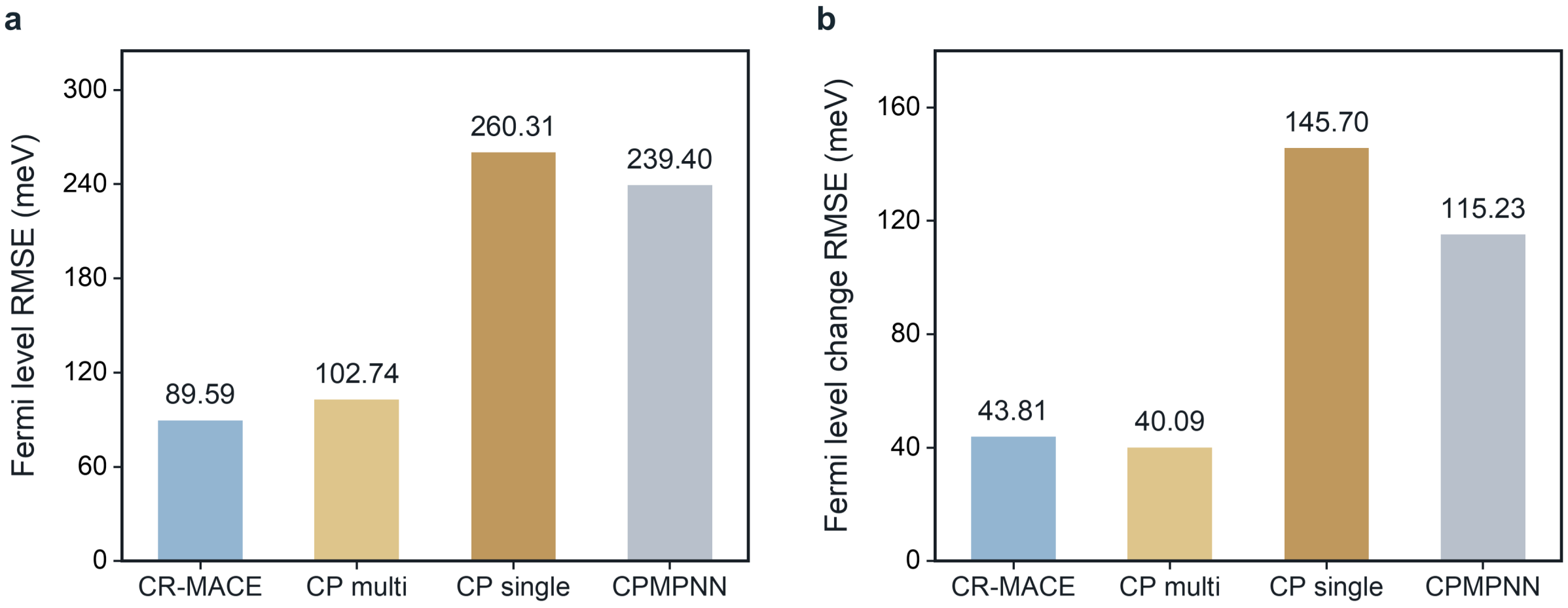

**Figure S12.** RMSEs for (a) the Fermi level and (b) its change relative to the Fermi level at the AIMD electron number $N_a$ for the same geometry.

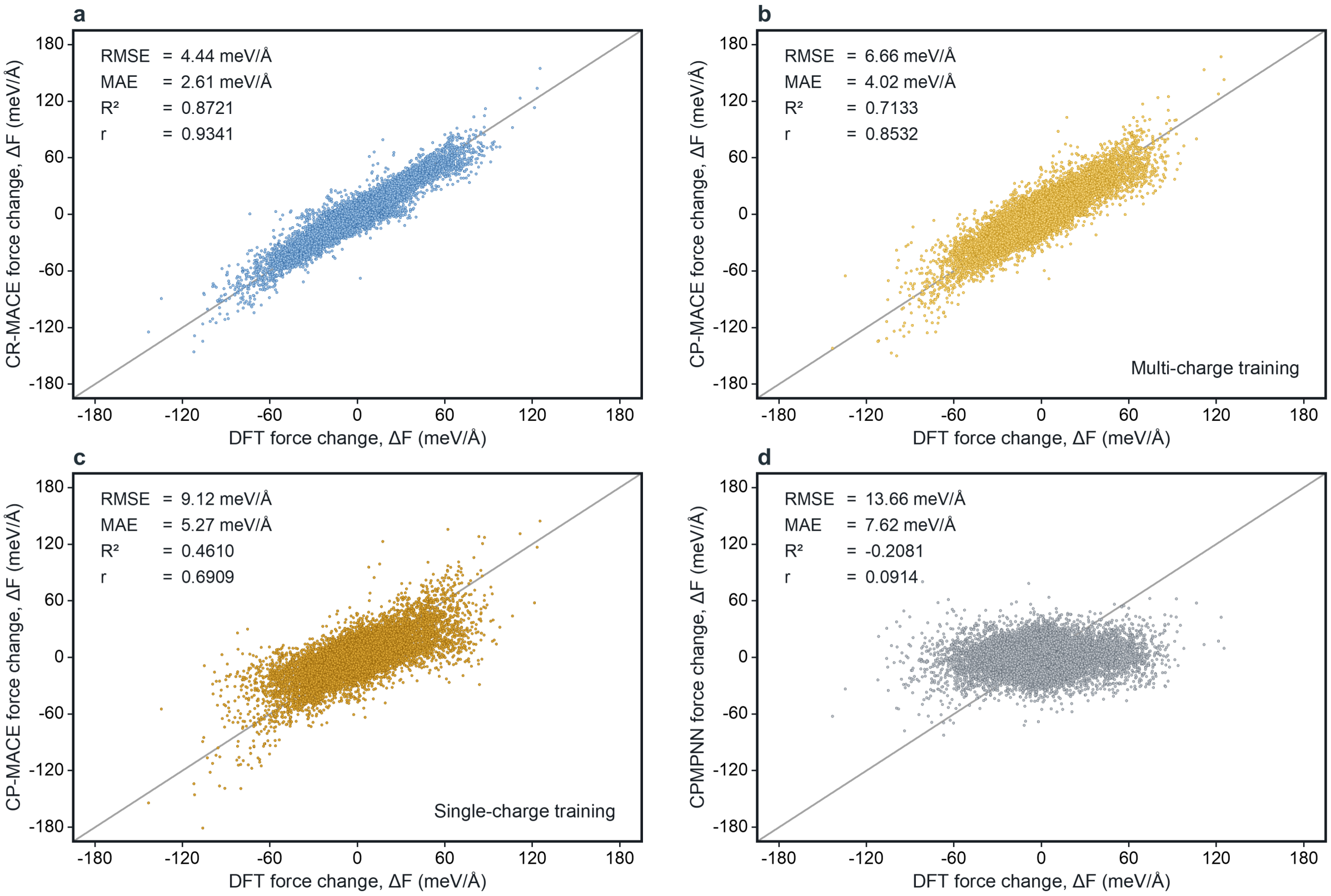

**Figure S13.** Predicted versus DFT changes in Cartesian force components upon charging for (a) CR-MACE, (b) multicharge CP-MACE, (c) single-charge CP-MACE, and (d) CPMPNN.

## S2.4 Constant-Potential Validation

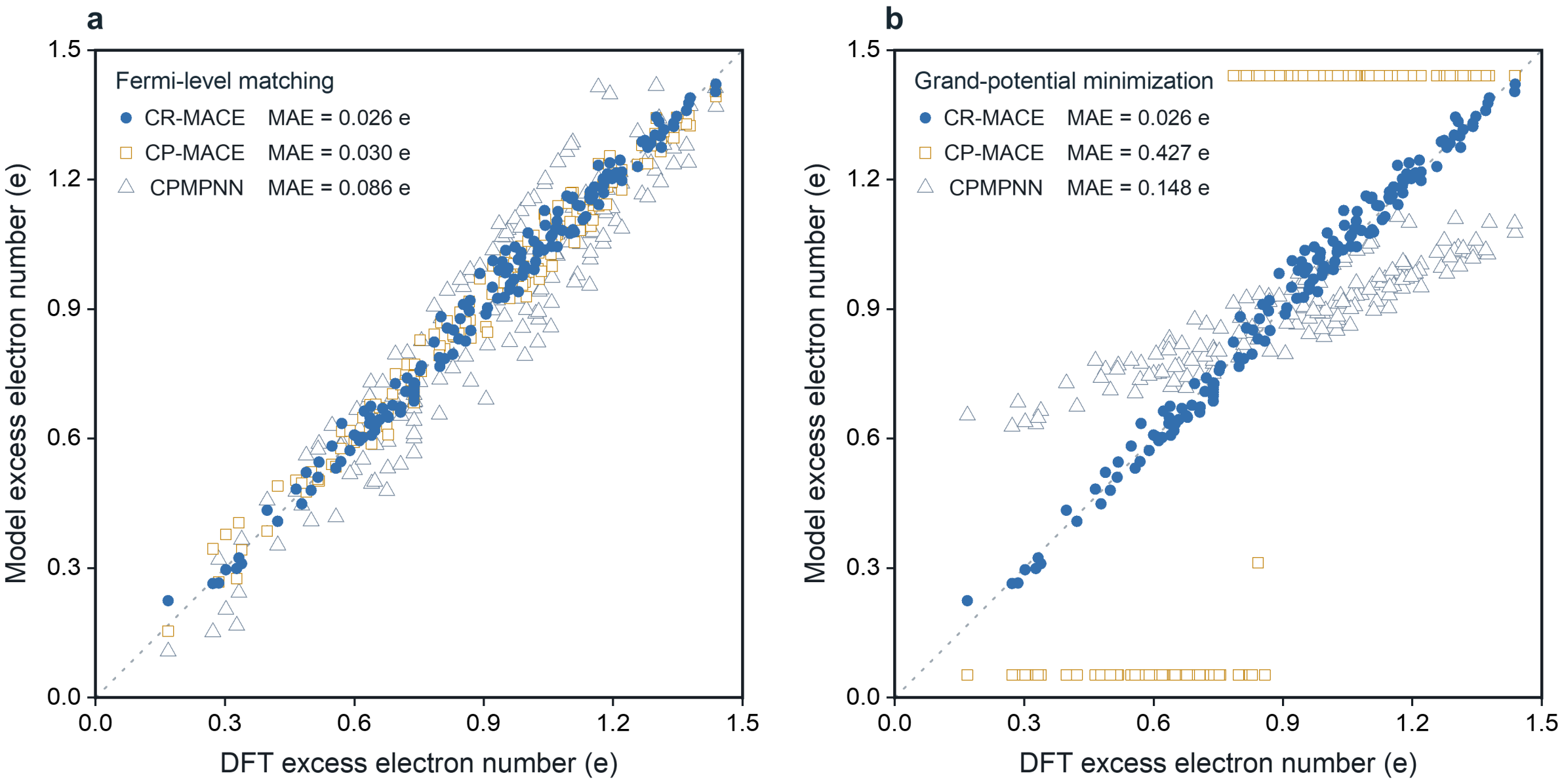

**Figure S14.** Predicted excess electron numbers obtained by (a) Fermi-level matching and (b) grand-potential minimization within the search interval, plotted against the DFT values for target Fermi levels accessible to all three models. Dashed lines indicate parity.

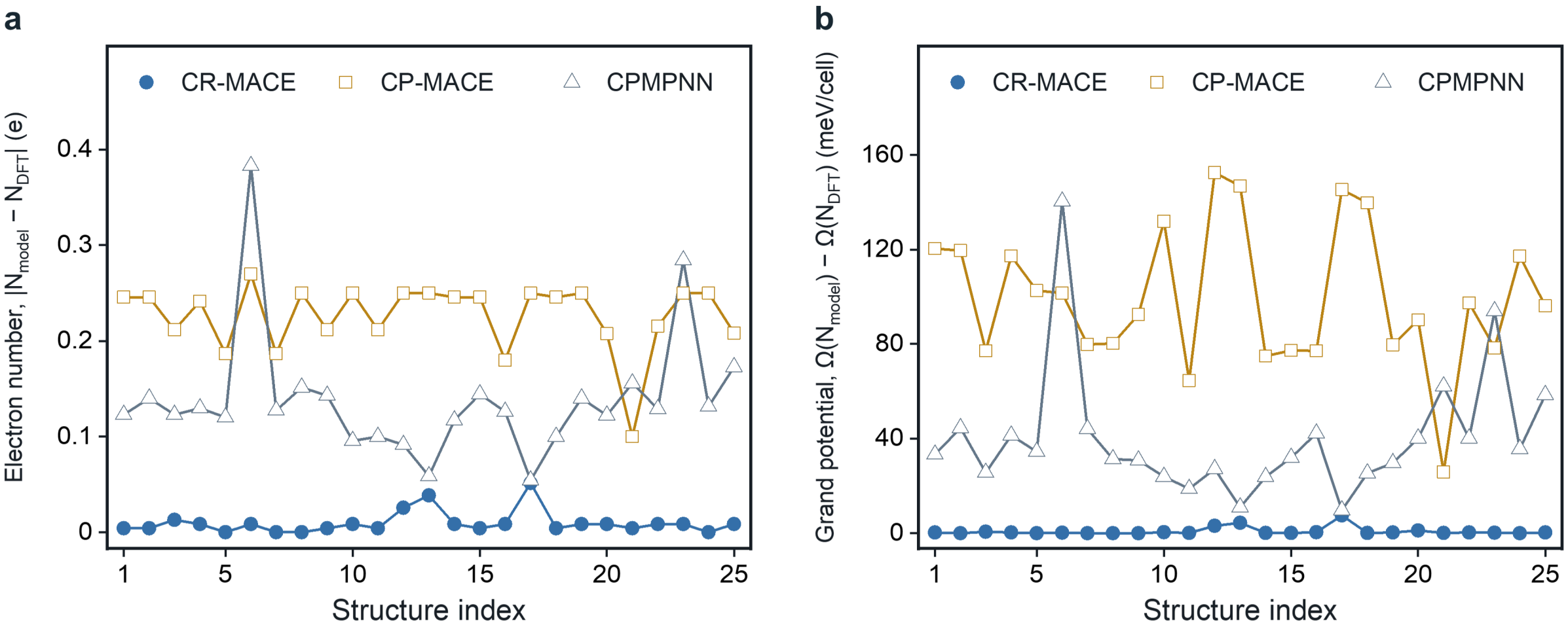

**Figure S15.** Selection among seven charge states. (a) Mean absolute error in the selected electron number and (b) mean excess grand potential evaluated with DFT, $\Omega_{DFT}(N_{model}) - \Omega_{DFT}(N_{DFT})$. Each point shows the mean error over the seven target Fermi levels for one configuration.

## S2.5 Size Transferability and Interfacial Water

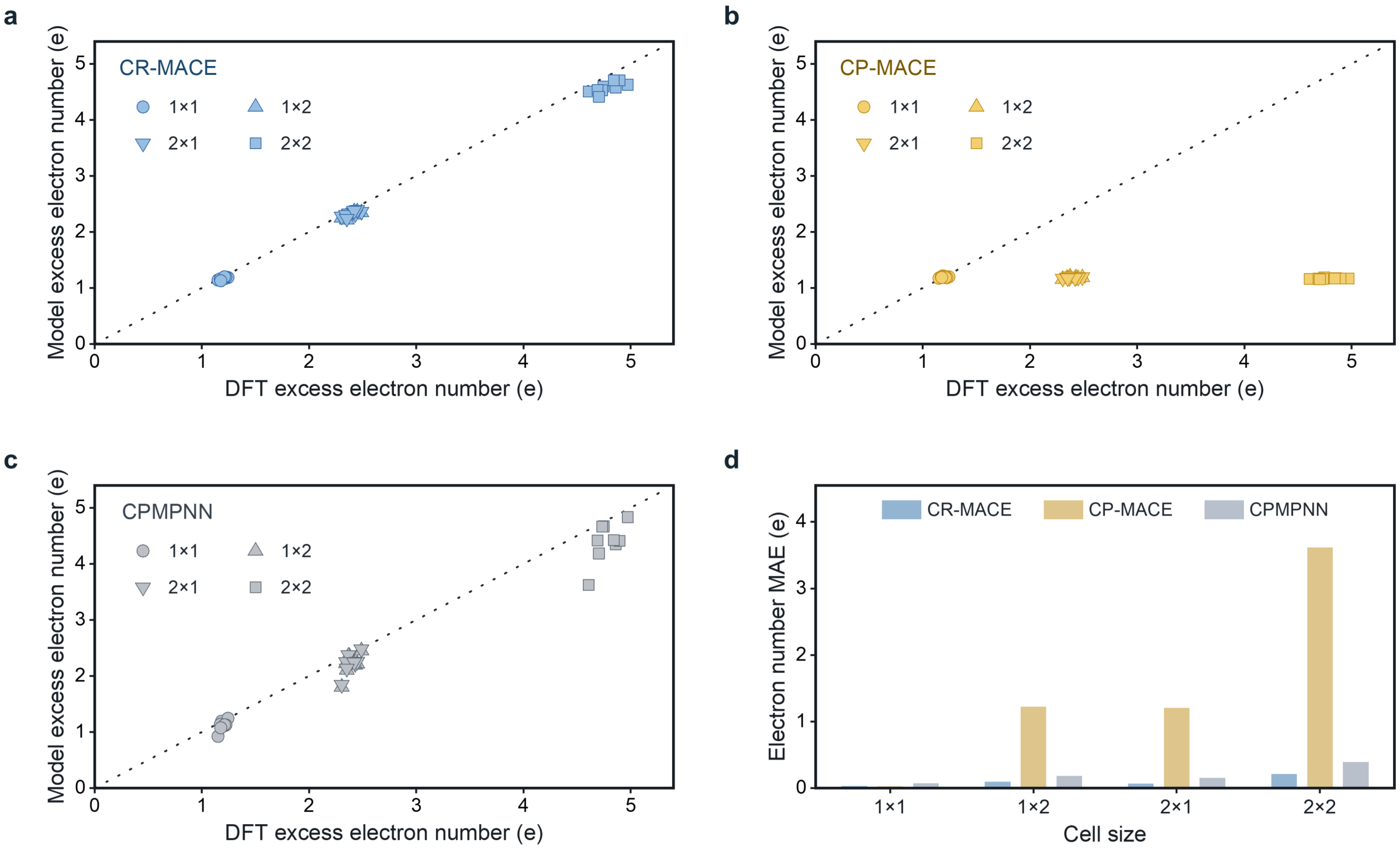

**Figure S16.** Predicted versus reference excess electron numbers at the DFT Fermi level for (a) CR-MACE, (b) CP-MACE, and (c) CPMPNN across four cell sizes. (d) Mean absolute error in the total excess electron number over nine configurations at each cell size.

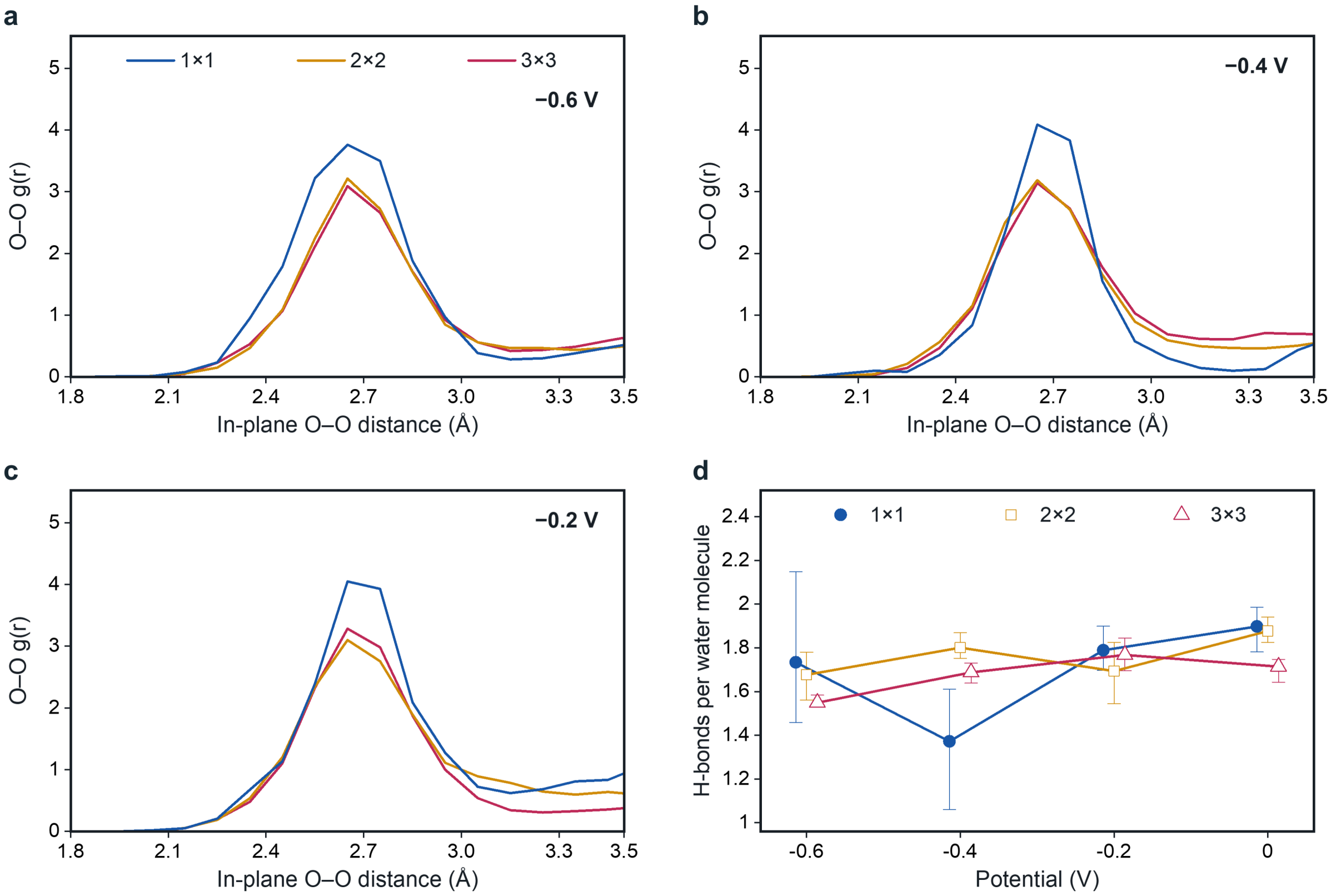

**Figure S17.** In-plane O–O radial distribution functions of first-layer water at (a) −0.6, (b) −0.4, and (c) −0.2 V versus RHE. (d) Mean number of intralayer hydrogen bonds per first-layer water molecule. Error bars show the minimum and maximum of five 1 ps block means.

## S2.6 Model Performance

**Table S1.** DFT comparison for the 175 fixed-charge validation states of Pt(111)/water.

| Quantity | Unit | CR-MACE | CP-MACE (multi) | CP-MACE (single) | CPMPNN |
|---|---|---|---|---|---|
| Energy | meV/atom | 0.17 | 0.89 | 2.18 | 7.84 |
| Force | meV/Å | 9.91 | 32.17 | 39.16 | 160.85 |
| Fermi level | meV | 89.59 | 102.74 | 260.31 | 239.40 |
| $\Delta E$ from energies | meV/cell | 18.40 | 154.87 | 374.78 | 173.25 |
| $\Delta E$ from Fermi levels | meV/cell | 18.07 | 21.89 | 52.40 | 51.77 |
| $\Delta F$ | meV/Å | 4.44 | 6.66 | 9.12 | 13.66 |
| $\Delta \mu$ | meV | 43.81 | 40.09 | 145.70 | 115.23 |
| $\Omega$ | meV/cell | 30.33 | 233.52 | 718.20 | 1337.90 |
| $\Delta\Omega$ | meV/cell | 17.03 | 224.75 | 677.72 | 112.02 |
| Excess grand potential | meV/cell | 0.79 | 99.44 | 155.29 | 40.01 |

The first nine rows report RMSEs. Changes in $E$, $F$, and $\mu$ are relative to the original AIMD state of each configuration. The $\Omega$ and $\Delta\Omega$ rows compare sampled minima and changes from the AIMD state, respectively (Figure S10). The last row gives the mean excess DFT grand potential of the selected states (Figure S15b).

**Table S2.** Model predictions for 15,000 frames from three independent constant-potential AIMD trajectories.

| $U$ (V) | Model | Energy (meV/atom) | Grand potential (meV/atom) | | Force (meV/Å) | Excess electron number | | | |
|---|---|---|---|---|---|---|---|---|---|
| | | RMSE | RMSE | MAE | RMSE | Mean ($e$) | RMSE ($e$) | MAE ($e$) | $r$ |
| −0.6 | CR-MACE | 0.99 | 0.44 | 0.36 | 36.52 | 1.165 | 0.031 | 0.027 | 0.867 |
| | CP-MACE | 1.72 | 0.62 | 0.53 | 48.13 | 1.148 | 0.060 | 0.052 | 0.329 |
| | CPMPNN | 23.81 | 22.01 | 19.00 | 178.90 | 1.110 | 0.127 | 0.100 | 0.164 |
| −0.4 | CR-MACE | 1.33 | 0.48 | 0.40 | 39.90 | 1.113 | 0.043 | 0.036 | 0.941 |
| | CP-MACE | 2.30 | 1.02 | 0.91 | 50.12 | 1.107 | 0.068 | 0.060 | 0.553 |
| | CPMPNN | 14.04 | 12.08 | 10.40 | 165.93 | 1.068 | 0.126 | 0.103 | 0.016 |
| −0.2 | CR-MACE | 1.01 | 0.35 | 0.29 | 35.28 | 1.015 | 0.034 | 0.027 | 0.811 |
| | CP-MACE | 1.86 | 0.98 | 0.88 | 45.31 | 1.012 | 0.050 | 0.041 | 0.335 |
| | CPMPNN | 21.40 | 18.69 | 17.40 | 175.62 | 0.921 | 0.149 | 0.123 | 0.289 |

Each of the three trajectories contributed 5,000 frames. Model energies and forces were evaluated at the predicted electron numbers. The mean DFT excess electron numbers at −0.6, −0.4, and −0.2 V versus RHE are 1.188, 1.144, and 1.037 $e$. Pearson’s $r$ measures the correlation between predicted and DFT excess electron numbers.

# Appendix S3 References